\documentclass[%
 aip,
 amsmath,amssymb,
 reprint,%
]{revtex4-1}

\usepackage{graphicx}% Include figure files
\usepackage{dcolumn}% Align table columns on decimal point
\usepackage{bm}% bold math
\usepackage[utf8]{inputenc}
\usepackage[T1]{fontenc}
\usepackage{mathptmx}
\usepackage{etoolbox}
\usepackage{comment}

\makeatletter
\def\@email#1#2{%
 \endgroup
 \patchcmd{\titleblock@produce}
  {\frontmatter@RRAPformat}
  {\frontmatter@RRAPformat{\produce@RRAP{*#1\href{mailto:#2}{#2}}}\frontmatter@RRAPformat}
  {}{}
}%
\makeatother
\begin{document}

\preprint{AIP/123-QED}

\title[Sample title]{Learning Temporal and Topological Representations for Nonlinear Time-Series Classification Using a Hybrid CNN–TDA Fusion Framework}
\author{Niket Girdhar}
\affiliation{%
Independent Researcher}%

\author{B. Rishab Antosh}
\email{rishabofficial2@gmail.com}
\affiliation{%
Five Angstrom LLP, Centre for Computational Informatics \& Research, MCC-MRF Innovation Park, Madras Christian College, Chennai, Tamil Nadu, India
}%

\date{\today}% It is always \today, today,

\begin{abstract}
Understanding and characterizing complex time series signals remain a fundamental challenge across science, engineering, and biomedical domains. While the current advancements in deep learning, specifically convolutional neural networks (CNNs), have effectively been able to learn the local temporal morphology, they often fail to capture the global underlying topology of the systems under study. Consequently, persistent homology (PH) from topological data analysis (TDA) provides a mathematical pipeline to analyze the topology of the reconstructed phase space of the system. Hence, in this work, we propose a novel hybrid CNN--TDA framework that leverages local morphological representations with global topological information for dynamical regime classification. The compact persistence-based descriptors obtained from PH are combined with CNN-derived latent representations through a learned adaptive-gated fusion mechanism, allowing the network to adaptively balance local and global information during classification. The framework is evaluated on electrocardiogram (ECG) signals from the PTB Diagnostic ECG Database under a binary classification formulation. The results obtained show that the framework has excellent classification scores, achieving a mean accuracy of $99.32\pm0.24\%$ and outperforming the baseline 1-D CNN model with a markedly lower log loss. These results demonstrate the potential of combining convolutional representations with topological descriptors to improve the classification of complex nonlinear dynamics from observed time series.
\end{abstract}

\maketitle

\section{Introduction}
\label{sec:intro}
Many physiological and nonlinear signals exhibit complex temporal behavior, including normal, quasinormal, and chaotic regimes \cite{ott2002chaos,strogatz2024nonlinear}. Consequently, accurate identification of these regimes still remains an important problem in nonlinear time series analysis \cite{sujith2020complex,khasawneh2016chatter,garfinkel1997quasiperiodicity,antosh2026data}. In real-world conditions, only a scalar observable of the system under study is made available (while the phase space trajectory is inaccessible). Traditional approaches relied on tools like phase-space reconstruction, Lyapunov exponents, correlation dimensions, entropy measures, and recurrence analysis for this problem \cite{rosenstein1993practical,tsay2018nonlinear}. Recent advancements in machine-learning and deep-learning approaches, including multilayer perceptrons (MLPs), recurrent neural networks (RNNs), and convolutional neural networks (CNNs), have paved the way to learn discriminative temporal patterns directly from the observed time series signals. While these approaches can effectively capture the local morphology, the other significant features, like the multiscale topological structure of the reconstructed attractor, have received comparatively less attention within such learning frameworks.

Consequently, Topological Data Analysis (TDA) \cite{munch2017user} provides a rigorous framework to analyze the shape and structure of the data across multiple scales. Particularly, persistent homology (PH) \cite{zomorodian2001computing,edelsbrunner2008persistent}, a flagship tool from TDA, quantifies topological features across different dimensions. PH framework can be applied in time series analysis using delay-coordinate or sliding-window embeddings, where a single observable data is converted into a reconstructed phase space. The work of Perea and Harer \cite{perea2015sliding} was one of the first set of contributions that established a theoretical connection between persistent homology and normality in sliding-window embeddings, providing an important foundation for topological analysis of time series. 

Subsequently, TDA has been integrated with machine learning and deep learning methods in the form of a feature extraction mechanism, topological descriptor, and vectorization technique \cite{adcock2013ring}. For instance, the work of Umeda \cite{umeda2017time} proposed a framework that made use of a Betti sequence derived from PH and employed it in a convolutional neural network-inspired architecture for volatile time-series classification. The work of Hofer et al. \cite{hofer2017deep} incorporated persistence diagrams (PDs) into deep neural networks such that they can be learned during training. Later, Carrière et al. \cite{carriere2020perslay} proposed PersLay, a graph-based neural network framework for learning vectorization of PDs. The work of Karan and Kaygun \cite{karan2021time} employed PH features obtained from time-delay embeddings for physiological time-series classification. Recently, topological representations obtained using two different filtration mechanisms have been coupled with convolutional architectures, such as GoogLeNet, for ECG signal-quality classification \cite{ren2023dynamic}. More recent studies continue to demonstrate the potential of PH-derived features and metrics for data-driven learning of nonlinear time series and biomedical signals \cite{ichinomiya2025machine, antosh2026topological, antosh2026leveraging}. 

Despite these advancements, many of the above-mentioned hybrid approaches treat TDA-derived metrics as feature inputs to the learning model. In parallel, deep learning and machine learning methods \cite{boulle2020classification,barrio2023deep,celletti2022classification,hassona2021time,corbetta2023neural} that directly operate on time series data have demonstrated the ability to learn discriminative signatures of dynamical regimes. However, such data-driven approaches do not encode information or take into account the geometric structure of the reconstructed attractor obtained through Takens' delay-coordinate embedding \cite{takens2006detecting}. This primarily led to raise two fundamental questions: 1) What additional dynamical information can topological descriptors provide beyond the representations learned directly from the observed time series? 2) Can the complementary information contained in learned temporal features and reconstructed-attractor topology be effectively integrated within a unified learning framework? Driven by these questions, we proceeded to process the time series through two parallel pipelines: a convolutional neural network (CNN) that learns discriminative temporal representations directly from the observed signal and a topological branch that characterizes the geometry of the reconstructed phase space through persistent homology. The obtained representations from both pipelines are projected to a common latent space and fused using an adaptive gated mechanism, allowing the model to make use of the complementary temporal and topological information from the two domains (that essentially operate differently). We benchmark this framework on real-world physiological ECG time-series data.  

\begin{figure*}
    \centering
    \includegraphics[width=1\linewidth]{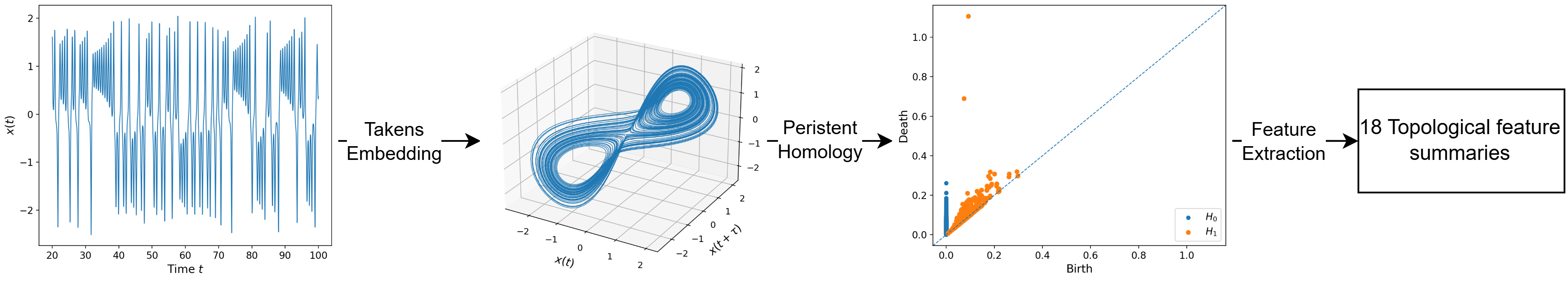}
    \caption{TDA branch pipeline}
    \label{fig:tda_pipeline}
\end{figure*}

\section{Topological Data Analysis}
Topological Data Analysis (TDA) provides a rigorous mathematical and computational framework to analyze the shape and structure of data \cite{ghrist2014elementary,munkres2018elements}. Specifically, persistent homology (PH) \cite{ghrist2008barcodes}, a marquee tool in TDA, has been widely used across diverse domains, including engineering, industrial systems, dynamical systems, and biomedical applications \cite{nicolau2011topology,crawford2016topological,bhattacharya2015persistent,vasudevan2013persistent}. PH characterizes topological features across multiple spatial scales and is commonly applied to point-cloud representations of data.

It is imperative to note that the objective is to investigate whether the phase space reconstruction contains features that are not captured directly by the one-dimensional time series data. Consequently, Takens' embedding theorem \cite{takens2006detecting} provides a framework called delay-coordinate embedding to reconstruct the phase space from the time series data, which opens a new direction to extract new information about the system's dynamics. 

\subsection{Phase-Space Reconstruction}
The theoretical foundation for this reconstruction is laid by Takens' embedding theorem, which establishes conditions under which the dynamics of a deterministic system can be reconstructed from observations of a single scalar variable or time series data. The theorem guarantees that under suitable conditions, the delay-coordinate reconstruction is diffeomorphic to the original phase-space dynamics \cite{packard1980geometry}. In simple terms, the reconstructed representation preserves the relevant topological properties of the underlying dynamical system.

For a discrete time series
\begin{equation}
X = \{x_1, x_2, \ldots, x_N\},
\end{equation}
a delay-coordinate embedding reconstructs the underlying state space,
\begin{equation}
\mathbf{v}_i =
[x_i, x_{i+\tau}, x_{i+2\tau}, \ldots,
x_{i+(m-1)\tau}],
\label{eq:delay_embedding}
\end{equation}
where $m$ is the embedding dimension and $\tau$ is the time delay. The reconstructed trajectory therefore contains
\begin{equation}
N-(m-1)\tau
\end{equation}
points in the $m$-dimensional embedding space. Here, the two critical parameters, time delay ($\tau$) and embedding dimension (m), are obtained using calculating the first minima for the mutual information plot \cite{fraser1986independentMI} and the saturation point of the false nearest neighbor plot \cite{kennel1992determining_dimension}. This transformation converts the scalar temporal sequence into a geometric representation in which the structure of the underlying dynamics can be examined. 

\subsection{Vietoris–Rips Filtration and Persistent Homology}
The phase-space reconstruction converts the one-dimensional time series data into a point cloud data (PCD). The obtained PCD is analyzed using a Vietoris-Rips filtration. For a distance threshold $\epsilon$ \cite{edelsbrunner2022computational}, two points are connected when their pairwise distance satisfies
\begin{equation}
d(\mathbf{v}_i,\mathbf{v}_j) \leq \epsilon.
\label{eq:vr_distance}
\end{equation}

As $\epsilon$ increases, additional edges, triangles, and higher-order simplices are introduced. This produces a nested sequence of simplicial complexes.
\begin{equation}
\mathcal{K}_{\epsilon_1} \subseteq
\mathcal{K}_{\epsilon_2} \subseteq \cdots \subseteq
\mathcal{K}_{\epsilon_n}.
\label{eq:vr_filtration}
\end{equation}

Persistent homology tracks the appearance and disappearance of topological structures throughout this filtration. During this filtration, topological features of different homological classes arise: connected components ($H_0$), loops or one-dimensional holes ($H_1$), voids or tunnels ($H_2$) and so on. Betti number ($\beta$) provides a framework to count these features for a homological class. 

For a topological feature for any class born at $b_i$ and destroyed at $d_i$, its persistence is defined as
\begin{equation}
p_i = d_i - b_i.
\label{eq:persistence}
\end{equation}
The birth and death coordinates are embedded in a two-dimensional plot called a persistence diagram (PD) \cite{ghrist2008barcodes}. The general thumb rule to interpret the PD: long-lived features are considered to be significant and are termed 'true features', while short-lived structures are generally considered artefacts and termed 'topological noise'. However, in our work, we restrict our analysis to $H_0$ and $H_1$ features \cite{ghrist2008barcodes}. 

\subsection{Topological Feature Extraction}
\label{topo_extract}
The topological features obtained from PH cannot be directly implemented for the machine learning (ML) analysis. The primary reason is that we require fixed-length vectors, and the number of topological features obtained varies with the nature of the time series signal. To counter this, vectorization or feature engineering can be used, which provides a way to summarize the features into fixed descriptive statistics. Consequently, in our analysis, we made use of four Carlsson coordinates \cite{adcock2013ring} and two statistical summaries as our vectorized input features. These statistics are:

\begin{enumerate}

    \item \textbf{Carlsson coordinate 1:}
    The first topological descriptor is defined as
    \begin{equation}
    f_1(\mathcal{D})
    =
    \sum_{i=1}^{M}
    b_i(d_i-b_i).
    \label{eq:carlsson_1}
    \end{equation}

    \item \textbf{Carlsson coordinate 2:}
    The second topological descriptor is given by
    \begin{equation}
    f_2(\mathcal{D})
    =
    \sum_{i=1}^{M}
    (d_{\max}-d_i)(d_i-b_i),
    \label{eq:carlsson_2}
    \end{equation}
    where
    \begin{equation}
    d_{\max}=\max_i d_i.
    \end{equation}

    \item \textbf{Carlsson coordinate 3:}
    The third topological descriptor is defined as
    \begin{equation}
    f_3(\mathcal{D})
    =
    \sum_{i=1}^{M}
    b_i^2(d_i-b_i)^4.
    \label{eq:carlsson_3}
    \end{equation}

    \item \textbf{Carlsson coordinate 4:}
    The fourth topological descriptor is given by
    \begin{equation}
    f_4(\mathcal{D})
    =
    \sum_{i=1}^{M}
    (d_{\max}-d_i)^2(d_i-b_i)^4.
    \label{eq:carlsson_4}
    \end{equation}

    \item \textbf{Persistence-diagram dispersion:}
    To characterize the geometric spread of the persistence points, the
    variance of their pairwise Euclidean distances is computed as
    \begin{equation}
    f_5(\mathcal{D})
    =
    \operatorname{Var}
    \left(
    \left\|
    (b_i,d_i)-(b_j,d_j)
    \right\|_2
    \right),
    \qquad i<j.
    \label{eq:pd_dispersion}
    \end{equation}

    \item \textbf{Mean persistence:}
    The mean persistence of the finite topological features is defined as
    \begin{equation}
    f_6(\mathcal{D})
    =
    \frac{1}{M}
    \sum_{i=1}^{M}
    (d_i-b_i).
    \label{eq:mean_persistence}
    \end{equation}

\end{enumerate}

The six descriptors are computed separately for the $H_0$ and
$H_1$ features and for $H_0\cup H_1$ features. Consequently, the resulting topological representation comprises 18 features, corresponding to six descriptors for each of the three topological features representations.

Before being supplied to the TDA multilayer perceptron, the features are standardized using statistics calculated exclusively from the training partition. For a feature $x$, the standardized value is given by
\begin{equation}
\hat{x} =
\frac{x-\mu_{\mathrm{train}}}
{\sigma_{\mathrm{train}}+\epsilon},
\label{eq:feature_standardization}
\end{equation}
where $\mu_{\mathrm{train}}$ and $\sigma_{\mathrm{train}}$ are the mean and standard deviation calculated from the training set, respectively, and $\epsilon$ is a small positive constant introduced to avoid division by zero.

In the proposed TDA branch, the time series is treated as an observation generated by an underlying dynamical process through Takens' embedding. Consequently, persistent homology summarizes structures that remain present across multiple scales. For normal or periodic dynamics, phase-space trajectories can exhibit repeated and organized geometric structure. Abnormal or chaotic dynamics can produce more complex attractor geometry. The persistence statistics provide a compact numerical description of these differences. Figure \ref{fig:tda_pipeline} illustrates the overall pipeline for the TDA branch. 

\section{Convolutional Neural Network Representation}
Convolutional neural networks (CNNs) are well suited to nonlinear time series analysis because convolutional filters can learn localized
temporal patterns directly from sampled waveforms \cite{book_NN}. In nonlinear signals, discriminative information may occur at multiple temporal scales, ranging from sharp local transitions and waveform morphology to broader temporal structures associated with cardiac rhythm. A CNN learns such representations hierarchically, with early layers extracting low-level temporal patterns and deeper layers combining these patterns into increasingly abstract representations \cite{goodfellow2016deep}. This avoids the need to manually define a complete set of morphology-based features and allows the representation to be optimized jointly with the classification objective.

In the present work, a multi-scale residual CNN branch is
used to obtain a 64-dimensional representation of the raw ECG signal, which is subsequently fused with a 64-dimensional representation derived from topological descriptors.

\section{Convolution Operation}

Let $x$ denote a one-dimensional input sequence. A convolutional filter with
kernel size $K$ computes a local weighted sum according to

\begin{equation}
y_i =
\sum_{k=0}^{K-1} w_k x_{i+k} + b,
\label{eq:conv}
\end{equation}

where $w_k$ denotes the learnable kernel coefficients and $b$ is the bias.
Multiple filters are learned in parallel, producing multiple feature maps.
Each filter can therefore learn to respond to a particular local temporal
pattern in the input signal.

For an input with $C_{\mathrm{in}}$ channels and $C_{\mathrm{out}}$ learned
filters, the convolution produces $C_{\mathrm{out}}$ output channels. In the
present application, the ECG is treated as a one-dimensional signal rather
than an image, and therefore one-dimensional convolution is used throughout
the CNN-signal branch.

\subsection{Batch Normalization and ReLU}

The convolutional layers are followed by batch normalization and a rectified
linear unit (ReLU) activation. Batch normalization normalizes intermediate
activations within a mini-batch according to

\begin{equation}
\hat{x} =
\frac{x-\mu_B}
{\sqrt{\sigma_B^2+\epsilon}},
\label{eq:batchnorm1}
\end{equation}

followed by a learned affine transformation,

\begin{equation}
y = \gamma \hat{x}+\beta,
\label{eq:batchnorm2}
\end{equation}

where $\mu_B$ and $\sigma_B^2$ denote the mini-batch mean and variance,
$\epsilon$ is a small numerical constant, and $\gamma$ and $\beta$ are
learnable parameters. The ReLU activation is defined as

\begin{equation}
f(x)=\max(0,x).
\label{eq:relu}
\end{equation}

The combination of convolution, normalization, and nonlinear activation
provides a stable and expressive feature-learning operation.

\subsection{Multi-Scale Residual CNN Branch}

The CNN-signal branch of the proposed hybrid architecture consists of an
initial $1\rightarrow32$ convolution followed by three multi-scale residual
blocks. Each residual block processes the input using three parallel
convolutional operations with kernel sizes $3$, $5$, and $7$:

\begin{equation}
y_3=C_3(x), \qquad
y_5=C_5(x), \qquad
y_7=C_7(x),
\label{eq:multiscale}
\end{equation}

where $C_3$, $C_5$, and $C_7$ denote convolutional operations with the
corresponding kernel sizes.

The resulting feature maps are concatenated along the channel dimension,

\begin{equation}
y=[y_3;y_5;y_7],
\label{eq:concat}
\end{equation}

and subsequently projected using a $1\times1$ convolution followed by batch
normalization,

\begin{equation}
z=\operatorname{BN}\left(C_1(y)\right).
\label{eq:projection}
\end{equation}

A residual shortcut is then added to the transformed representation:

\begin{equation}
h=\operatorname{ReLU}\left(z+\mathcal{S}(x)\right),
\label{eq:residual}
\end{equation}

where $\mathcal{S}$ denotes either an identity mapping or a $1\times1$
convolution used to match the number of channels and, where required, the
temporal resolution of the two branches. The three residual blocks use the following channel configuration presented in Table. \ref{tab:resblocks}.

\begin{table}[ht]
\centering
\caption{Configuration of the multi-scale residual CNN blocks.}
\label{tab:resblocks}
\begin{tabular}{c c c c}
\hline
Block & Input channels & Output channels & Stride \\
\hline
1 & 32  & 64  & 2 \\
2 & 64  & 128 & 2 \\
3 & 128 & 128 & 1 \\
\hline
\end{tabular}
\end{table}

The use of parallel kernels enables the network to simultaneously capture
short-, intermediate-, and relatively long-range temporal patterns. The
residual connections facilitate the propagation of information across the
network and improve optimization of the deeper representation. Adaptive
average pooling is subsequently applied, followed by a linear projection to
obtain the 64-dimensional CNN-signal representation,

\begin{equation}
r\in\mathbb{R}^{64}.
\label{eq:rawrepresentation}
\end{equation}

\section{Fusion Mechanism}
The CNN and TDA branches provide complementary representations of the
same time series. The raw CNN learns discriminative temporal patterns directly from the observed waveform, whereas the TDA branch characterizes structural properties of the reconstructed trajectory through persistent-homology descriptors. The aim of this work is to combine the abilities of these two branches through a fusion mechanism. 

The simplistic option would be to concatenate both the representations but
this would not explicitly take into account their relative contributions. Hence, we propose an adaptive gating mechanism which can be used to combine the two representations. To implement this schema, the feature vectors obtained from both the branches have to be of the same dimension. But if we compare Eqn. \ref{eq:rawrepresentation} and features extracted from TDA (see Sec. \ref{topo_extract}), we see that the dimensions are not the same.

\subsection{TDA Multilayer Perceptron Branch}
To counter this issue, we transform the feature vectors produced by TDA branch into a compact learned representation using a multilayer perceptron (MLP) with the architecture

\begin{equation}
18\rightarrow128\rightarrow64.
\end{equation}

The first linear transformation is followed by ReLU activation, batch
normalization, and dropout with probability $0.30$. The second transformation
produces the 64-dimensional topological representation and is followed by
ReLU activation and dropout with probability $0.20$. The resulting
representation is denoted by

\begin{equation}
t\in\mathbb{R}^{64}.
\label{eq:tdarepresentation}
\end{equation}

The MLP allows nonlinear combinations of the persistence-based descriptors to
be learned from the classification objective rather than treating the
individual topological statistics as independent features. The resulting
64-dimensional representation also places the TDA and CNN signal
branches in a common latent dimensionality for subsequent fusion.

Now, Eqn. \ref{eq:feature_vector} and Eqn. \ref{eq:tdarepresentation} are concatenated to form

\begin{equation}
z=[r;t]\in\mathbb{R}^{128}.
\label{eq:fusionconcat}
\end{equation}
The concatenated representation is passed through a two-layer gating network.
The scalar gate is defined as

\begin{equation}
\alpha =
\sigma\left(
W_2
\operatorname{ReLU}
\left(
W_1[r;t]+b_1
\right)
+b_2
\right),
\label{eq:gate}
\end{equation}

where $\sigma(\cdot)$ denotes the sigmoid function. The gate produces a
sample-dependent scalar

\begin{equation}
\alpha\in(0,1).
\end{equation}

The scalar nature of the gate assigns a single sample-level weight to each
branch rather than an independent weight to every feature dimension.

\subsection{Gated Fusion and Classification Head}

The final fused representation is obtained as

\begin{equation}
f=\alpha r+(1-\alpha)t,
\label{eq:fusion}
\end{equation}

where $f\in\mathbb{R}^{64}$. Values of $\alpha$ approaching one indicate
greater reliance on the raw CNN representation, whereas values approaching
zero indicate greater reliance on the TDA representation. Since $\alpha$ is
learned jointly with the classification objective, the relative contribution
of the two representations is data-dependent rather than manually specified.
The fused representation is passed through a fully connected classification
head with architecture

\begin{equation}
64\rightarrow64\rightarrow32\rightarrow C,
\end{equation}

where $C=2$ for the binary PTB classification task. ReLU activations are
applied between the linear transformations, with dropout probabilities of
$0.25$ and $0.20$ in the corresponding hidden layers.

The class logits are given by

\begin{equation}
o=W_cf+b_c,
\label{eq:logits}
\end{equation}

and the class probabilities are obtained using the softmax function,

\begin{equation}
P(y=c)=
\frac{\exp(o_c)}
{\sum_{j=1}^{C}\exp(o_j)}.
\label{eq:softmax}
\end{equation}

The predicted class is

\begin{equation}
\hat{y}
=
\underset{c}{\arg\max}\;P(y=c).
\label{eq:prediction}
\end{equation}

\begin{figure*}
    \centering
    \includegraphics[width=0.97\linewidth]{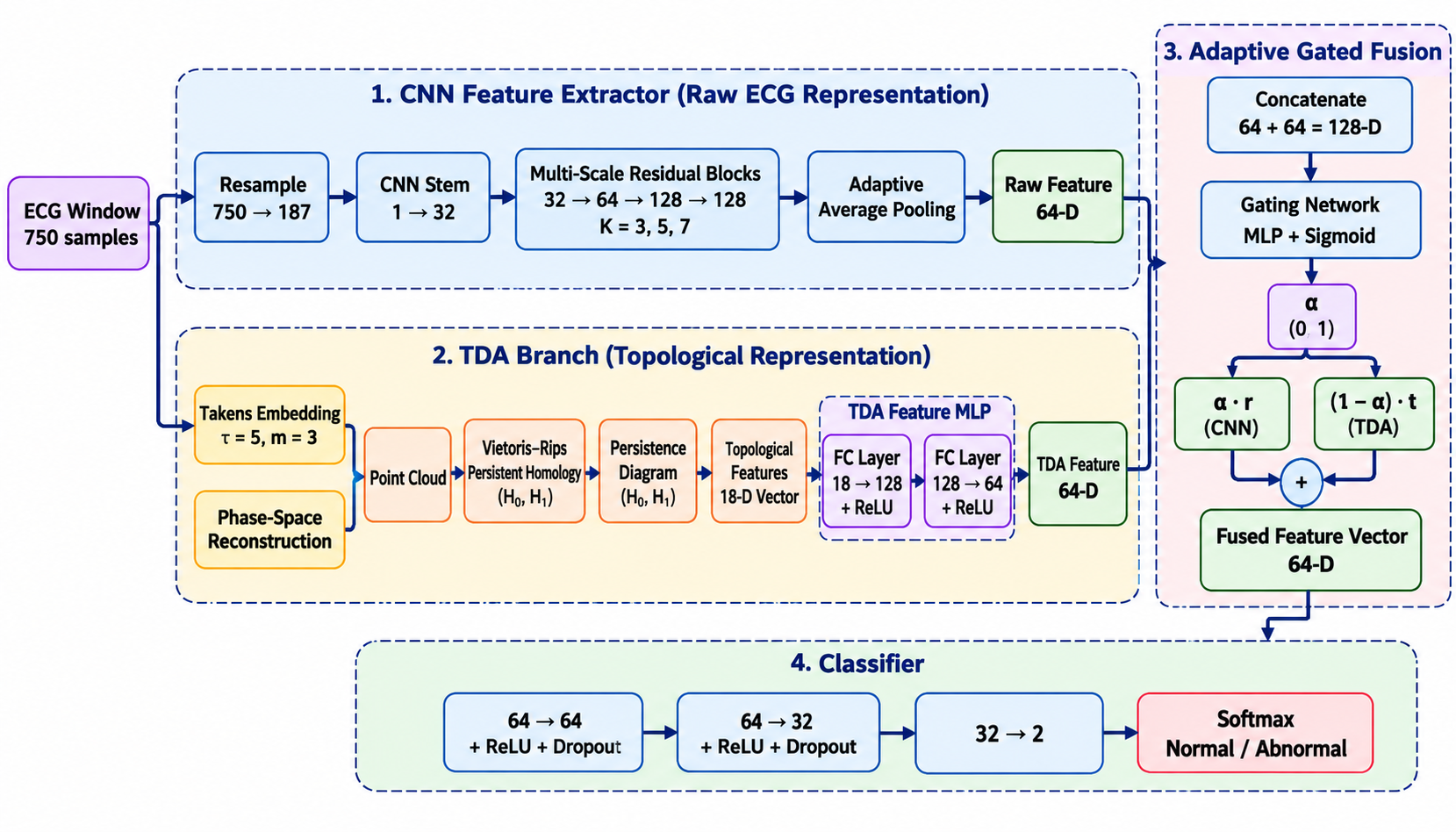}
    \caption{Complete pipeline of the CNN--TDA fusion architecture.}
    \label{fig:overall_arch}
\end{figure*}

The learned fusion coefficient provides a diagnostic measure of the relative
contribution of the two representations. This coefficient should
not, however, be interpreted as a causal feature-importance measure because
the gate operates at the representation level and is learned jointly with the complete classification model. A complete workflow of the proposed architecture is provided in Fig. \ref{fig:overall_arch}.

\section{Evaluation Metrics and Optimization}

\begin{enumerate}
    \item Confusion-Matrix Quantities: For binary classification, predictions can be categorized as true positives (TP), true negatives (TN), false positives (FP), and false negatives (FN). These quantities provide the basis for the evaluation metrics.

    \item Accuracy: Accuracy measures the fraction of correctly classified samples.

\[
\mathrm{Accuracy}
=
\frac{TP+TN}
{TP+TN+FP+FN}.
\]
It provides an overall measure of correctness but can be misleading when
classes are highly imbalanced.

\item Precision: It measures the proportion of predicted positive samples that are
correct:

\[
\mathrm{Precision}
=
\frac{TP}
{TP+FP}.
\]
Higher precision indicates fewer false-positive predictions.

\item Macro F1: For $C$ classes, Macro F1 is defined as
\[
\mathrm{Macro\text{-}F1}
=
\frac{1}{C}
\sum_{c=1}^{C} F_{1,c},
\]
where the class-wise F1-score is
\[
F_{1,c}
=
2\frac{\mathrm{Precision}_c\,
\mathrm{Recall}_c}
{\mathrm{Precision}_c+\mathrm{Recall}_c}.
\]
Every class receives equal weight, making Macro F1 useful for evaluating
performance across all classes.

\item Weighted F1: Weighted F1 accounts for the number of samples in
each class:
\[
\mathrm{Weighted\text{-}F1}
=
\sum_{c=1}^{C}
\frac{n_c}{N}F_{1,c},
\]
where $n_c$ is the number of samples in class $c$ and $N$ is the
total number of samples.

\item Macro Recall: Macro Recall is the arithmetic mean of the recall
values calculated separately for each class:
\[
\mathrm{Macro\ Recall}
=
\frac{1}{C}
\sum_{c=1}^{C}\mathrm{Recall}_c,
\]
where
\[
\mathrm{Recall}_c
=
\frac{TP_c}{TP_c+FN_c}.
\]
Macro Recall assigns equal importance to each class, irrespective of
its number of samples.

\item Balanced Accuracy: Balanced Accuracy is the mean of the
class-wise recall values. For binary classification, it is defined as
\[
\mathrm{Balanced\ Accuracy}
=
\frac{\mathrm{Sensitivity}+\mathrm{Specificity}}{2},
\]
where
\[
\mathrm{Sensitivity}=\frac{TP}{TP+FN},
\qquad
\mathrm{Specificity}=\frac{TN}{TN+FP}.
\]
It is less sensitive to class imbalance than conventional accuracy.

\item Log Loss: For $N$ samples and $C$ classes, the logarithmic loss
is defined as
\[
\mathrm{LogLoss}
=
-\frac{1}{N}
\sum_{i=1}^{N}
\sum_{c=1}^{C}
y_{ic}\log(p_{ic}),
\]
where $y_{ic}$ is the ground-truth indicator for sample $i$ and class
$c$, and $p_{ic}$ is the predicted probability for the corresponding
class. Lower log loss indicates better probabilistic predictions.

\end{enumerate}

\subsection{Bayesian Hyperparameter Optimization}
The hyperparameters of each model are selected using Gaussian-process
Bayesian optimization \cite{burkov2019hundred}. The optimization consists of 30 trials, with 10 initial randomly sampled configurations followed by 20 Bayesian optimization trials using the expected-improvement criterion. At each stage, the candidate configurations are evaluated on the validation set, and the configuration achieving the highest validation Macro F1 is retained. Macro F1 is used as the optimization objective because the study focuses on binary classification and seeks to maintain balanced performance across the two classes.

\subsection{Training and Model Selection}
The selected hyperparameters are fixed after Bayesian optimization. Each model is subsequently trained independently using 30 random seeds. The final test results are reported as

\begin{equation}
\mathrm{Performance} = \mu \pm \sigma,
\label{eq:mean_std}
\end{equation}

where $\mu$ denotes the mean performance across the 30 independent seeds and
$\sigma$ denotes the corresponding standard deviation. This repeated-seed
protocol reduces the likelihood that the reported result is attributable to a favourable random initialization or a particular stochastic training
trajectory. 
%------------------------------------------------------------------------

\section{Results}

\subsection{PTB ECG Dataset}

\begin{figure*}
    \centering
    \includegraphics[width=1\linewidth]{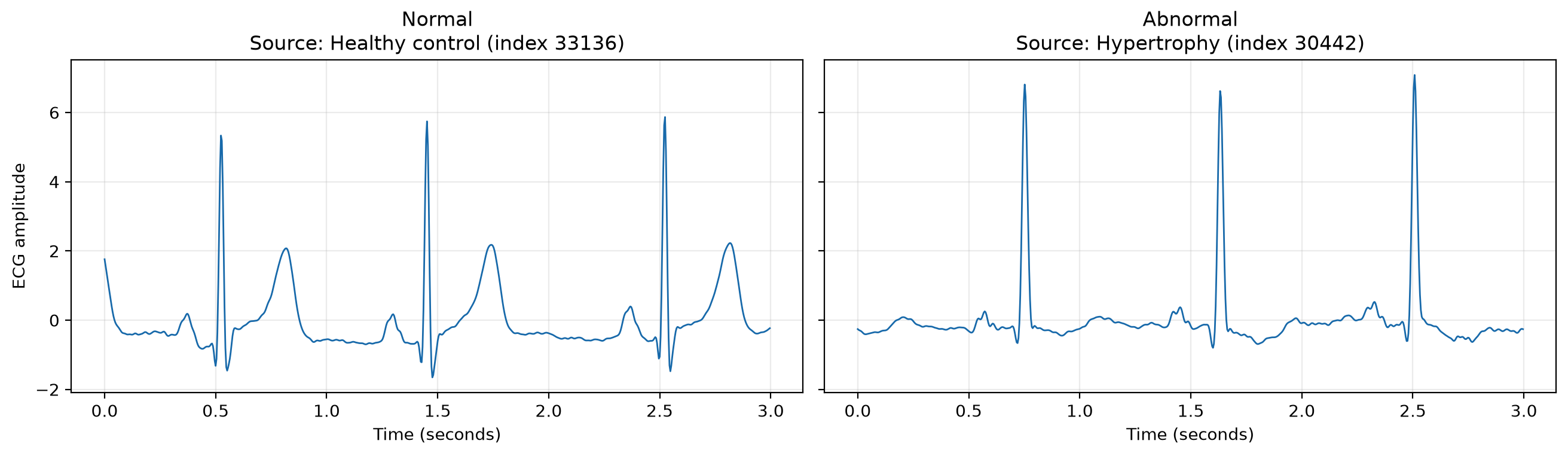}
    \caption{Sampled ECG signal from normal (left) and abnormal (right) classes.}
    \label{fig:normal_abnormal}
\end{figure*}

The proposed framework was evaluated using the PTB Diagnostic ECG Database
\cite{bousseljot1995nutzung, pollard_physionet_2026}
under a binary classification formulation. The source data contain 38,868
ECG windows, each represented by 750 samples. For the present study,
myocardial infarction (MI) records were excluded from the analysis. Healthy
control recordings were assigned to the \textit{normal} class, while the
remaining retained non-MI diagnostic categories, including cardiomyopathy,
dysrhythmia, hypertrophy, and other retained diagnostic classes, were grouped into the \textit{abnormal} class. In Fig. \ref{fig:normal_abnormal}, we show a representative signal from each class. 

Following this filtering procedure, 12,065 ECG windows were retained,
comprising 6,190 normal and 5,875 abnormal samples. The resulting class
distribution is therefore relatively balanced. Class-weighted focal loss and
weighted sampling were nevertheless retained during training.

\begin{comment}

\begin{table}[ht]
\centering
\caption{Mapping of the original PTB diagnostic categories to the binary
classification task.}
\label{tab:ptb_label_mapping}
\begin{tabular}{ll}
\hline
\textbf{Original diagnostic category} & \textbf{Binary label} \\
\hline
Healthy control & normal \\
Cardiomyopathy, dysrhythmia, hypertrophy, & \\
other retained non-MI classes & Abnormal  \\
Myocardial infarction & Excluded \\
\hline
\end{tabular}
\end{table}

\end{comment}
The dataset is partitioned using stratified row-level splitting. The resulting partition consisted of 70\% training, 15\% validation, and 15\% test samples, as shown in Table. \ref{tab:ptb_partition}.

\begin{table}[ht]
\centering
\caption{Stratified partition of the PTB ECG dataset.}
\label{tab:ptb_partition}
\begin{tabular}{lrrr}
\hline
\textbf{Partition} & \textbf{Total} & \textbf{normal} & \textbf{Abnormal } \\
\hline
Training   & 8,445 & 4,333 & 4,112 \\
Validation & 1,810 & 928   & 882 \\
Test       & 1,810 & 929   & 881 \\
\hline
Total      & 12,065 & 6,190 & 5,875 \\
\hline
\end{tabular}
\end{table}

\subsection{Preprocessing and Data Augmentation}

For the proposed hybrid model, each 750-point ECG window is resampled to
187 points. The resulting representation is used by both the raw multi-scale
CNN branch and the TDA feature-extraction pipeline. The resulting
18-dimensional TDA feature matrix is standardized using statistics estimated
exclusively from the training partition.

During training, data augmentation consists of multiplicative amplitude
scaling sampled from the interval $[0.9,1.1]$, circular temporal shifts with
integer offsets from $-10$ to $9$, and additive Gaussian perturbations. No
augmentation is applied to the validation or test partitions.

\subsection{Bayesian-Selected Hyperparameters}

The hyperparameters of the proposed hybrid CNN--TDA model were selected
through Bayesian optimization. The optimization consisted of 30 trials,
with 10 initial randomly sampled configurations followed by 20 Bayesian
optimization trials using the expected-improvement acquisition criterion.
Macro F1 on the validation set was used as the optimization objective.

The optimal set of hyperparameter configurations selected for the proposed hybrid model is summarized in Table. \ref{tab:hybrid_hyperparameters}.

\begin{table}[ht]
\centering
\caption{Bayesian-selected hyperparameters of the proposed hybrid CNN--TDA
model.}
\label{tab:hybrid_hyperparameters}
\begin{tabular}{lc}
\hline
\textbf{Hyperparameter} & \textbf{hybrid CNN--TDA} \\
\hline
Learning rate & 0.0005684378 \\
Weight decay & 0.0063050978 \\
Focal-loss $\gamma$ & 1.2269784 \\
Augmentation noise std. & 0.0107784 \\
Batch size & 32 \\
\hline
\end{tabular}
\end{table}

\begin{figure}
    \centering
    \includegraphics[width=0.8\linewidth]{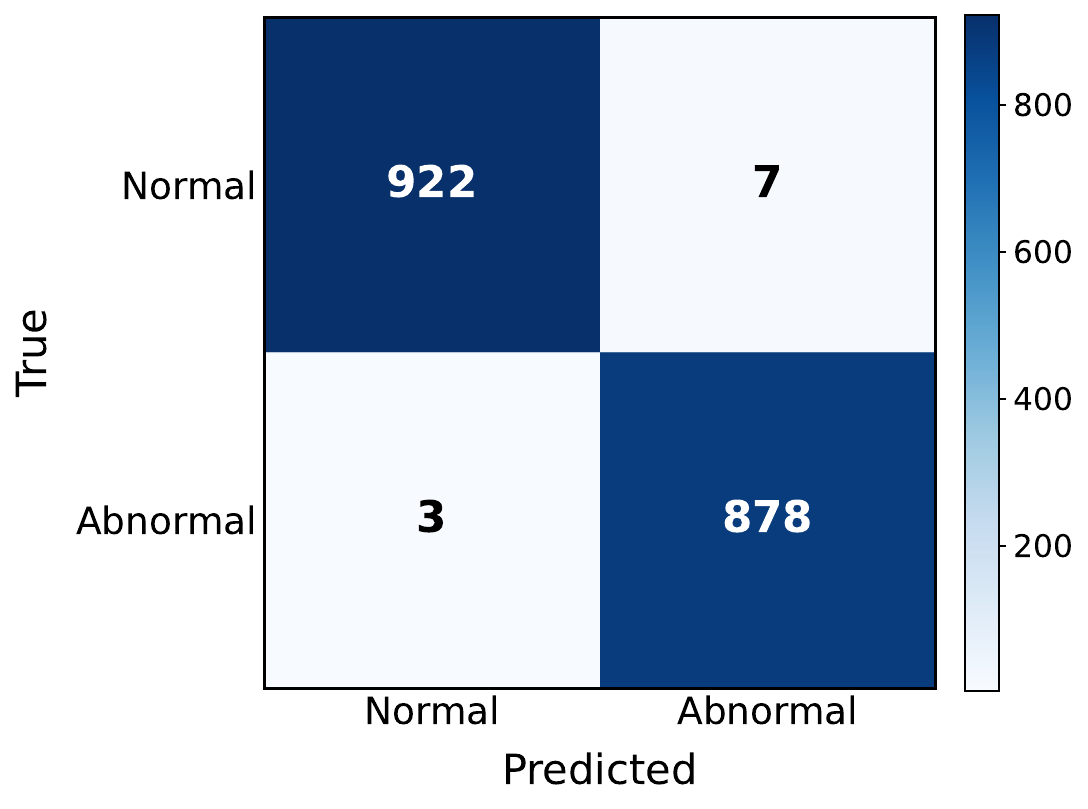}
    \caption{Representative confusion matrix for the hybrid CNN--TDA model for one random seed trial.}
    \label{fig:cnf_mat}
\end{figure}

The proposed hybrid CNN--TDA model was evaluated over 30 independent random
seeds. The final test performance was reported as the mean and standard
deviation across the independent runs. The resulting mean accuracy was

\begin{equation}
\mathrm{Accuracy}=0.9932\pm0.0024.
\end{equation}

\begin{comment}
The complete performance of the proposed hybrid model is summarized in
Table~\ref{tab:hybrid_results}.

\begin{table}[ht]
\centering
\caption{Thirty-seed performance of the proposed hybrid CNN--TDA model on
the PTB test set. Results are reported as mean $\pm$ standard deviation.}
\label{tab:hybrid_results}
\begin{tabular}{lc}
\hline
\textbf{Metric} & \textbf{hybrid CNN--TDA} \\
\hline
Accuracy & $0.9932\pm0.0024$ \\
Macro F1 & $0.9932\pm0.0024$ \\
Weighted F1 & $0.9932\pm0.0024$ \\
Macro Precision & $0.9932\pm0.0024$ \\
Macro Recall & $0.9932\pm0.0024$ \\
Balanced Accuracy & $0.9932\pm0.0024$ \\
Log Loss & $0.0251\pm0.0112$ \\
MCC & $0.9865\pm0.0048$ \\
Cohen's Kappa & $0.9864\pm0.0048$ \\
Abnormal  F1 & $0.9930\pm0.0025$ \\
normal F1 & $0.9934\pm0.0023$ \\
\hline
\end{tabular}
\end{table}    
\end{comment}

\subsection{Interpretation of the Fusion Gate}

Across the 30-seed hybrid evaluation, the mean fusion coefficient was

\begin{equation}
\alpha=0.880542\pm0.027955.
\end{equation}

Given the fusion operation

\begin{equation}
f=\alpha r+(1-\alpha)t,
\end{equation}

the result indicates that the trained model assigns a relatively greater
average weight (approx. 88\%) to the raw CNN representation. However, this observation does not imply that the TDA branch is redundant. The TDA representation remains part of the fused representation and contributes (approx. 12\%) to the final classification decision.

It is critical to note that the mean value of $\alpha$ should be interpreted as an aggregate description of the learned fusion behaviour rather than as a direct measure of feature importance. These values rather indicate the relative branch weighting learned by the model across the evaluated samples. However, to determine the independent contribution of each branch would require additional experiments, such as comparing the proposed hybrid model with a CNN-only model while keeping the remaining architecture and experimental conditions as consistent as possible.

% ============================================================
% BASELINE COMPARISON
% ============================================================

\subsection{Comparison with the Raw 1-D CNN Baseline}
We perform a baseline comparison study (a controlled ablation study) by repeating the same experimental conditions using a baseline raw 1-D convolutional neural network. This will help us justify how the proposed hybrid CNN--TDA architecture fairs well in comparison to the standalone 1-D CNN architecture. The baseline network consists of a conventional one-dimensional convolutional feature-extraction pathway followed by a classification head. 

The baseline model operates directly on the original 750-point ECG windows, without resampling or topological feature extraction. The hidden dimension and main dropout rate of the baseline model were treated as tunable hyperparameters. We used the same Bayesian optimization method to configure the optimal hyperparameters. The selected values were

\begin{equation}
h=255,
\end{equation}

\begin{equation}
p_{\mathrm{dropout}}=0.3801362,
\end{equation}

with a learning rate of $0.0041052347$, weight decay of $0.0000934411$,
focal-loss parameter $\gamma=3.4102743$, augmentation noise standard
deviation of $0.0011397$, and batch size of 64.

\begin{figure}
    \centering
    \includegraphics[width=1\linewidth]{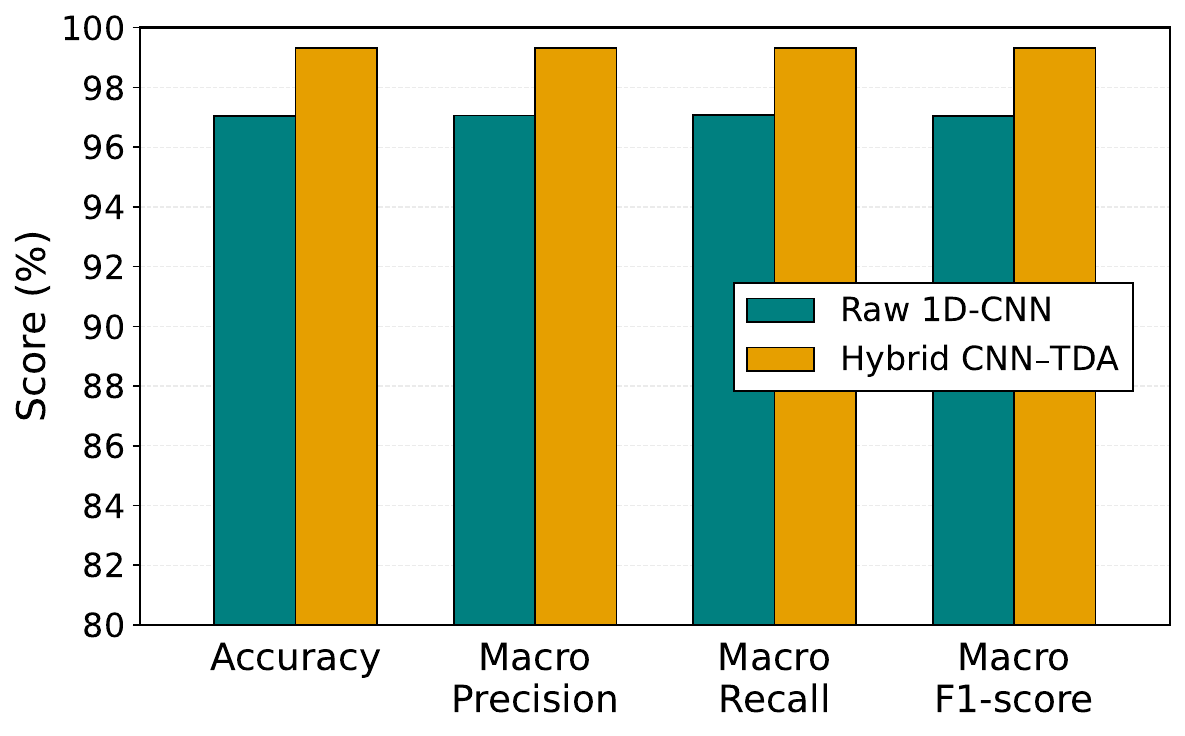}
    \caption{Comparison of metrics between the proposed hybrid CNN--TDA and the raw 1-D CNN.}
    \label{fig:metrics_comparison}
\end{figure}

\subsection{Metrics Comparison}
The final baseline evaluation was performed over 30 independent random
seeds. In Fig. \ref{fig:metrics_comparison}, we show the evaluation metrics obtained by 1-D CNN and then compare it with hybrid CNN--TDA. We clearly see that the proposed hybrid model outperformed the baseline 1-D CNN in all the departments. In addition, the mean and standard deviation of the metrics obtained across all 30 independent seeds are presented in Table. \ref{tab:ptb_results}.

\begin{table*}[ht]
\centering
\caption{Thirty-seed performance comparison between the raw 1-D CNN baseline
and the proposed hybrid CNN--TDA model on the PTB test set. Results are
reported as mean $\pm$ standard deviation.}
\label{tab:ptb_results}
\begin{tabular}{lcc}
\hline
\textbf{Metric} & \textbf{Raw 1-D CNN} & \textbf{hybrid CNN--TDA} \\
\hline
Accuracy & $0.9705\pm0.0126$ & $0.9932\pm0.0024$ \\
Macro F1 & $0.9705\pm0.0127$ & $0.9932\pm0.0024$ \\
Weighted F1 & $0.9705\pm0.0126$ & $0.9932\pm0.0024$ \\
Macro Precision & $0.9706\pm0.0126$ & $0.9932\pm0.0024$ \\
Macro Recall & $0.9708\pm0.0127$ & $0.9932\pm0.0024$ \\
Balanced Accuracy & $0.9708\pm0.0127$ & $0.9932\pm0.0024$ \\
Log Loss & $0.2030\pm0.0548$ & $0.0251\pm0.0112$ \\
\hline
\end{tabular}
\end{table*}

\begin{comment}
    MCC & -- & $0.9865\pm0.0048$ \\
Cohen's Kappa & -- & $0.9864\pm0.0048$ \\
Abnormal  F1 & -- & $0.9930\pm0.0025$ \\
Normal F1 & -- & $0.9934\pm0.0023$ \\
\end{comment}

The hybrid CNN--TDA model achieves a mean accuracy of $0.9932\pm0.0024$
across the 30 independent seeds, compared with $0.9705\pm0.0126$ for the
raw 1-D CNN baseline. The corresponding absolute difference in mean accuracy
is 0.0227, equivalent to 2.27\%. The hybrid model also
exhibits lower variability across the 30 independent seeds, with the
standard deviation of accuracy decreasing from 0.0126 for the baseline to
0.0024 for the hybrid model.

The baseline achieves a mean Macro F1 score of $0.9705\pm0.0127$, while the
hybrid model achieves $0.9932\pm0.0024$. More importantly, the baseline 1-D CNN log loss is $0.2030\pm0.0548$ whereas the hybrid model demonstrated a value of $0.0251\pm0.0112$ which implies an 87.6\% reduction. This is an important observation as log loss is a measure of probabilities assigned to the correct classes. Hence, the interpretation is that the hybrid model assigns higher probabilities to the ground-truth classes on average, reflecting improved probabilistic prediction performance in addition to its higher classification scores. 

\section{Discussion and Conclusion}

In this work, we proposed a novel hybrid CNN--TDA architecture that combines local temporal representations learned directly from time-series observations with global topological descriptors obtained through persistent homology. The primary motive was to investigate whether the topological features extracted from the reconstructed phase-space trajectories could enhance or improve the morphological information learned by CNNs from the time series. To achieve this, the proposed framework combines CNN features with vectorized topological features through a gated fusion mechanism.

The proposed framework was evaluated on the PTB ECG dataset under a binary
classification formulation. The proposed hybrid model achieved a mean
classification accuracy of $0.9932\pm0.0024$ across 30 independent random
seeds. The corresponding Macro F1 score was $0.9932\pm0.0024$, while the
Matthews correlation coefficient reached $0.9865\pm0.0048$. These results
demonstrate high classification performance and low variability across
independent training runs for the considered experimental configuration.

A controlled ablation study was conducted by comparing the baseline raw 1-D CNN with the proposed hybrid framework. The baseline achieved a mean accuracy of $0.9705\pm0.0126$, whereas the hybrid model achieved $0.9932\pm0.0024$, corresponding to an absolute difference of 2.27\%. The hybrid model also outperformed in all the evaluation metrics considered. Interestingly, the corresponding log loss values were $0.2030\pm0.0548$ for the baseline and $0.0251\pm0.0112$ for the hybrid model, which indicates that the hybrid architecture potentially increases the probabilistic predictions.

An important insight from this study is that ECG classification, or any complex time series signal classification, may benefit from moving beyond the predominantly time-series-based representations used in many data-driven approaches. Although CNNs effectively capture temporal morphology or patterns, the integration of topological features/summaries provides an additional perspective on the underlying structure of the signal dynamics. This in turn highlights the potential value of integrating dynamical and topological information in data-driven study approaches to ECG or nonlinear signal classification. 

Future work can focus on the generalizability of the proposed temporal-topological learning architecture across different neural networks. This includes recurrent neural networks, transformer-based models and graph-based networks. These architectures offer different mechanisms for capturing the patterns from time series signals and examining whether topological descriptors offer complementary information would be an interesting study.  Such investigations could help establish whether the benefits observed in the present CNN-based framework arise from a specific architectural configuration or reflect a more general advantage of integrating dynamical and topological information for time-series classification.

\section{Funding}
No funding was received for this work. 

\section{Conflict Of Interest}
We would like to state that there is no conflict of interest among the authors.

\section{Data Availability}
The dataset used in this study is publicly available at PhysioNet (https://www.physionet.org/content/ptbdb/1.0.0/) \cite{bousseljot1995nutzung,pollard_physionet_2026}. 

\section{Authors' Contribution}
Niket Girdhar contributed to the methodology, computational analysis, visualization, and writing of the original manuscript. Rishab Antosh B conceptualized and designed the study, contributed to the methodology, validation, and visualization, reviewed and edited the manuscript, and supervised the study.

\nocite{*}
\bibliography{ref}% Produces the bibliography via BibTeX.

\end{document}